\documentclass[aps,prl,twocolumn,superscriptaddress,floatfix,nobibnotes]{revtex4-2}
\usepackage{amsmath,amssymb,amsfonts}
\usepackage{graphicx}
\usepackage{physics}
\usepackage{bm}
\usepackage{subcaption}
\usepackage{ragged2e}
\DeclareCaptionJustification{paperjustified}{\justifying\setlength{\parindent}{0pt}}
\usepackage{booktabs}
\usepackage{xcolor}
\usepackage[colorlinks=true,linkcolor=blue,citecolor=blue,urlcolor=blue,
bookmarks=true,bookmarksopen=true,bookmarksnumbered=true,
pdfusetitle,breaklinks=true]{hyperref}

\newcommand{\appsection}[2]{%
\refstepcounter{section}\section*{\Alph{section}.\ \ #1}\label{#2}}

\begin{document}
	
\title{Hybrid Remez–Chebyshev FFNN--VMC framework for adiabatic gauge potentials}

\author{Yichi Zhang}
\email[Contact author: ]{zhangyichi@sxu.edu.cn}
\affiliation{College of Physics and Electronic Engineering, Shanxi University, Taiyuan, Shanxi 030006, China}
\affiliation{Collaborative Innovation Center of Extreme Optics, Shanxi University, Taiyuan, Shanxi 030006, China}
\author{Xu Zhao}
\affiliation{College of Physics and Electronic Engineering, Shanxi University, Taiyuan, Shanxi 030006, China}
\affiliation{Collaborative Innovation Center of Extreme Optics, Shanxi University, Taiyuan, Shanxi 030006, China}
\author{Xinbo Li}
\affiliation{Sanli Honors College, School of Physics and Electronics Engineering, Shanxi University, Taiyuan, Shanxi 030006, China}
\author{Haozhe Wang}
\affiliation{College of Physics and Electronic Engineering, Shanxi University, Taiyuan, Shanxi 030006, China}
\affiliation{Collaborative Innovation Center of Extreme Optics, Shanxi University, Taiyuan, Shanxi 030006, China}
\author{Min Feng}
\affiliation{College of Physics and Electronic Engineering, Shanxi University, Taiyuan, Shanxi 030006, China}
\affiliation{Collaborative Innovation Center of Extreme Optics, Shanxi University, Taiyuan, Shanxi 030006, China}
\author{Ruyue Guo}
\affiliation{College of Physics and Electronic Engineering, Shanxi University, Taiyuan, Shanxi 030006, China}
\affiliation{Collaborative Innovation Center of Extreme Optics, Shanxi University, Taiyuan, Shanxi 030006, China}
\author{Ximo Wang}
\affiliation{College of Physics and Electronic Engineering, Shanxi University, Taiyuan, Shanxi 030006, China}
\affiliation{Collaborative Innovation Center of Extreme Optics, Shanxi University, Taiyuan, Shanxi 030006, China}

\begin{abstract}
Certifying finite-time counterdiabatic state preparation requires controlling approximation, initialization and propagation errors. We combine weighted Remez--Chebyshev filters with neural quantum states and derive continuous-time leakage and sufficient-order bounds under explicit spectral and initialization conditions. Finite-size tests distinguish weighted Remez filters from analytical truncations and certify selected neural-input protocols. Exact-ground calculations establish positive final-infidelity lower bounds over specified low-order Bose--Hubbard coefficient classes. Optimized Ising and Bose--Hubbard candidates at production orders admit positive-error and zero-free-neighborhood certificates. For the specified open ferromagnetic Ising path with a positive longitudinal field, we prove a uniform gap throughout the bond-cutting family and a chain-length-uniform final local trace-distance bound for analytic Chebyshev driving with a growing spectral window, exact ground-state initialization, and fixed duration. A certified construction with an evolving matrix product state and a fixed-width neural correction yields local convergence in probability under the stated resource schedules, with adjustable bond dimension. Finite-size tests provide accuracy and resource diagnostics.
\end{abstract}
\maketitle
\flushbottom
\setlength{\parskip}{0pt}

\section{Introduction}
Programmable quantum matter relies on low-error entanglement, coherent control and reconfigurable connectivity~\cite{Evered_Xu_Li_Geim_Lukin_2026}. These capabilities provide a hardware basis for engineered state preparation and for control protocols that can be tested independently across architectures. Adiabatic preparation balances nonadiabatic transitions against decoherence. Ideal counterdiabatic (CD) driving suppresses transitions by adding the adiabatic gauge potential (AGP) to the Hamiltonian~\cite{Berry_2009,Sels_Polkovnikov_2017,Hatomura_Takahashi_2021,Demirplak_Rice_2003,Chen_2010_STA}. The AGP is fixed by the instantaneous spectrum but is defined only up to an operator commuting with the Hamiltonian. Its evaluation and the choice of representative therefore both affect shortcut accuracy. Algebraic, Krylov and polynomial formulations recast the AGP as a hierarchy of systematic approximations with conditional guarantees~\cite{Takahashi_delCampo_2024,Morawetz_Polkovnikov_2025,Finžgar_Notarnicola_Cain_Lukin_Sels_2025}. Weighted actions, Floquet constructions and crossing-stability analyses extend this toolbox to densely packed, modulated or nearly crossed spectra~\cite{Ohga_Hatomura_2026,Schindler_Bukov_2024,Cardoso_2024}. Experimental shortcuts have been demonstrated in few-level platforms, superconducting circuits and nonintegrable spin chains~\cite{Guéry-Odelin_Ruschhaupt_Kiely_Torrontegui_Martínez-Garaot_Muga_2019,Chakrabarti_Ash_Mazets_Chen_Kurizki_2025,Hou_Yao_Zhao_Rehan_Li_Li_Lutz_Lin_Du_2025,Zhou_Ji_Nie_Yang_Chen_Bian_Peng_2020,Yin_Li_Allcock_2022,Zheng_Xu_Wang_2022}. Interacting systems nevertheless require joint assessment of construction cost, operator complexity and preparation error. A shortcut that is accurate in isolation can still exceed the control budget once compiled.

Variational and nested-commutator ansatzes restrict the search to a tractable operator algebra~\cite{Sels_Polkovnikov_2017,Claeys_Pandey_Sels_Polkovnikov_2019,Cepaite_Polkovnikov_Daley_Duncan_2023,Xie_Seki_Yunoki_2022}, and tensor-network constructions trade that restriction for contraction cost~\cite{Kim_Fishman_Sels_2024}. Digitized optimization, initialization, feedback and annealing address complementary objectives, trading gate count, control amplitude and success probability differently~\cite{Wurtz_Love_2022,Chai_Han_Wu_2022,Chandarana_Hegade_2022,Hegade_Chen_Solano_2022,Chandarana_Vieites_2023,Malla_Sukeno_Yu_2024,Hegade_Portfolio_2022,Passarelli_Lucignano_2023}. Neural quantum states offer flexible representations~\cite{Carleo_Troyer_2017,Carleo_Review_2019}, but their optimization and dynamical stability require separate assessment~\cite{Sobral_Perle_Scheurer_2025,Denis_Carleo_2025,Pei_Clark_2024,Gravina_Savona_Vicentini_2025,Sinibaldi_Hendry_Vicentini_Carleo_2024,Medvidovic_RobledoMoreno_2024,Lange_VanDeWalle_Abedinnia_Bohrdt_2024,Hermann_et_al_2023,DeepNQS_Optimization_2024}. Open-system, projected and time-dependent methods likewise require careful sampling~\cite{Reh_Schmitt_Gaerttner_2021,Sinibaldi_Giuliani_Carleo_Vicentini_2023,LopezGutierrez_Mendl_2022,Zhang_Xing_Xu_Poletti_2025,VanDeWalle_Schmitt_Bohrdt_2025}. However, exact spectral AGPs require eigenstates and transition energies and may exceed accessible controls. Accuracy therefore depends on the basis, the objective and the path. Sampled residuals constrain the action only at sampled frequencies. A ground-weighted action probes transitions out of the ground state, while a Hilbert--Schmidt action includes transitions between excited states. A bound on final infidelity requires control of the ground-coupled residual along the path~\cite{Finžgar_Notarnicola_Cain_Lukin_Sels_2025}. Higher orders improve the scalar approximation but enlarge operator support and conditioning demands. Nested commutators generate Pauli weight that grows with order~\cite{vanVreumingen_2024,Morawetz_Polkovnikov_2024,Cipolla_Durastante_2026,Grabarits_Balducci_delCampo_2026}. In sampled constructions, the residual is itself a Monte Carlo estimate. Its statistical error must be separated from the deterministic truncation error, because a favorable sampled residual can reflect noise rather than spectral accuracy. Grid convergence, neural-target agreement and the distinction between finite-step observations and continuous-time statements therefore require separate error budgets, a separation we maintain throughout.

We combine feed-forward neural-network variational Monte Carlo (FFNN--VMC) endpoints with odd Chebyshev AGP filters~\cite{Finžgar_Notarnicola_Cain_Lukin_Sels_2025,Hatomura_Takahashi_2021,Takahashi_delCampo_2024}. Our amplitude budget tracks in-window approximation, uncovered transitions, initialization, and propagation. Historical scans use finite-grid weighted Remez exchange with protocol-specific $\gamma$, including $\gamma=0$. Separate tests use the analytical truncation. We derive conditional leakage and sufficient-order bounds and certify low-order Bose--Hubbard coefficient classes and selected high-order neighborhoods. Benchmarks span Ising, Bose--Hubbard, and one Kitaev block. A separate t-VMC example evolves the neural parameters~\cite{Gravina_Savona_Vicentini_2025,Sinibaldi_Giuliani_Carleo_Vicentini_2023,VanDeWalle_Schmitt_Bohrdt_2025}. For the longitudinal Ising chain, a growing window yields a uniform local error bound. A moving MPS permits a fixed-width neural correction.

Digitized CD suppresses quench-induced defects in the reported settings~\cite{Visuri_2026_critical}. Finite-time control has also been demonstrated in superconducting circuits~\cite{Yin_Li_Allcock_2022,Zheng_Xu_Wang_2022,Chandarana_Hegade_Montalban_2023,Ji_Koenig_Polian_2024,CardenasLopez_Retamal_Chen_2023}, neutral atoms~\cite{Zhang_Hegade_2026}, and trapped ions~\cite{Kumar_Hegade_Oliveira_Solano_GomezCadavid_AlbarranArriagada_2025}. Hardware comparisons require platform-specific compilation, locality, amplitude, and noise budgets~\cite{Evered_Xu_Li_Geim_Lukin_2026}. Annealing diagnostics probe gaps and transitions~\cite{Mori_Kawabata_Matsuzaki_2024}. Quantum speed limits separately constrain runtime~\cite{Chen_2023}. Appendix~\ref{sec:app-worstcase} states the shared-filter minimax rate under duration and control caps. The Supplemental Material supplies the proof.

\section{Analysis of the Ising chain}\label{sec:theory}
Quantum Ising dynamics and critical passage provide established benchmarks~\cite{delCampo_Rams_Zurek_2012,Dziarmaga_2010,Polkovnikov_2011}. We use the open transverse-field Ising chain
\begin{equation}
H=-J\sum_{i=1}^{L-1}\sigma_i^z\sigma_{i+1}^z
-\Gamma\sum_{i=1}^L\sigma_i^x-h_z\sum_{i=1}^L\sigma_i^z,
\end{equation}
with $L=8$, $J=1$, $\Gamma(s)=0.5+0.3s$, and $h_z=0$ or $0.5$. The integrable code uses the opposite transverse-field sign, related to this convention by a fixed on-site rotation; states and operators are transformed consistently. We set $\hbar=1$ in the numerical calculations and retain it in analytical formulas.

Let $O=\partial_s H$ and $\omega_{mn}=E_m-E_n$. The finite-grid weighted Remez construction approximates $f_\gamma(\omega)=\omega/(\omega^2+\gamma^2)$ on $[\Delta,\Omega]$ by
\begin{equation}
p(\omega)=\omega\sum_{j=0}^{d-1}\beta_jT_j\!\left(\frac{2\omega^2-\Omega^2-\Delta^2}{\Omega^2-\Delta^2}\right),
\end{equation}
so that~\cite{Finžgar_Notarnicola_Cain_Lukin_Sels_2025}
\begin{equation}
\langle\phi_m|\widetilde A_s|\phi_n\rangle=-i\hbar p(\omega_{mn})O_{mn}.
\end{equation}
The algebraically equivalent nested-commutator representation is
\begin{equation}
\widetilde A_s^{(d)}=-i\hbar\sum_{k=1}^d c_k\mathcal L^{2k-1}O,
\qquad\mathcal L=[H,\cdot].
\end{equation}
The production scans in this section evaluate the polynomial in the instantaneous energy basis, avoiding Chebyshev-to-monomial conversion. The nested-commutator form is therefore a formal operator representation in these production scans, rather than a demonstrated large-system propagation algorithm. Equivalence of the operator formulas does not establish equal numerical conditioning or computational cost.

\begin{figure}[!t]
\centering
\begin{subfigure}[t]{\columnwidth}
\centering
\includegraphics[width=0.83\columnwidth]{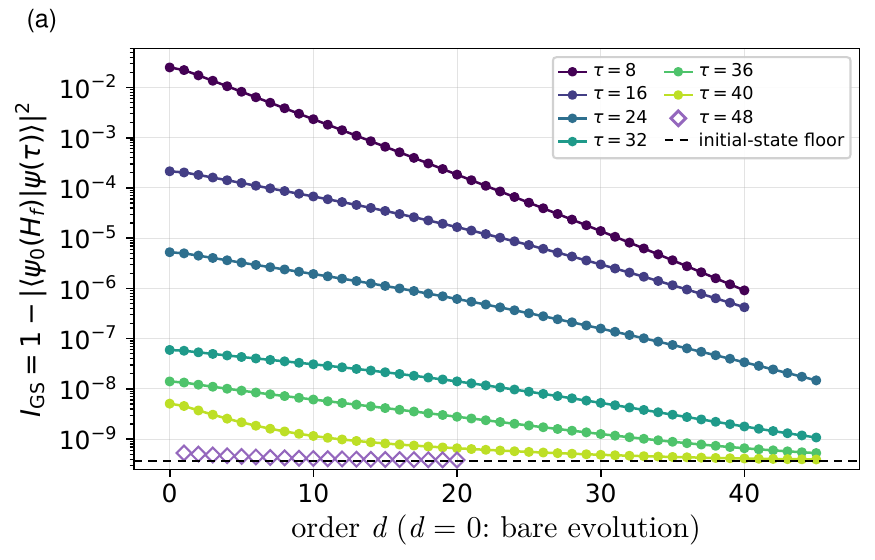}
\phantomsubcaption
\label{fig:main_compare_integrable_igs}
\end{subfigure}

\vspace{4pt}
\begin{subfigure}[t]{\columnwidth}
\centering
\includegraphics[width=0.83\columnwidth]{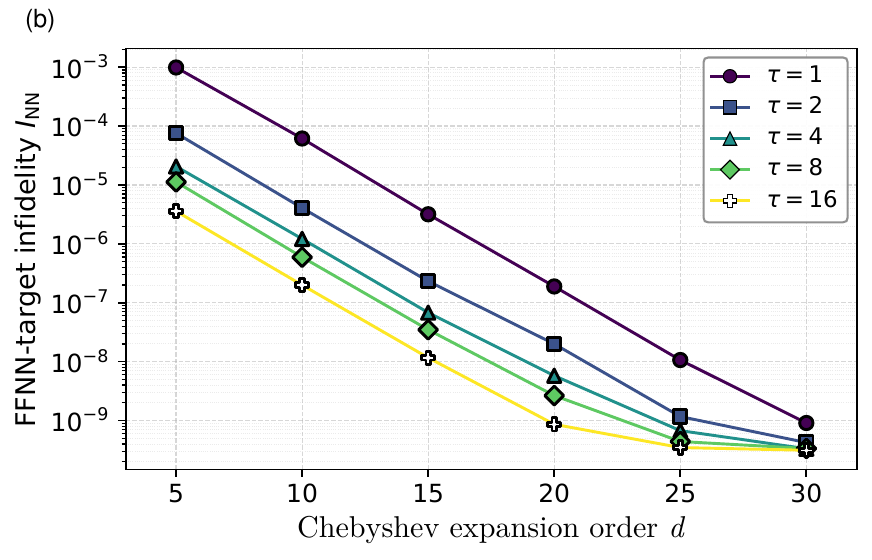}
\phantomsubcaption
\label{fig:main_compare_nonintegrable_duration}
\end{subfigure}
\captionsetup{justification=paperjustified,singlelinecheck=false,format=plain}
\caption{Ising diagnostics under distinct protocols and targets. (a) Exact-ground infidelity $I_{\rm GS}$ for the integrable smooth ramp from the saved FFNN input. The dashed line marks the initial-state error $3.73\times10^{-10}$, not a final-error lower bound. (b) Neural-target infidelity $I_{\rm NN}$ for the nonintegrable linear ramp at $d=5,10,15,20,25,30$ and $\tau=1,2,4,8,16$, using shared trained endpoints and $400\tau$ steps. Lines connect computed points. Detailed grids and protocol settings are given in the Supplemental Material; the distinct targets preclude a controlled cross-panel ranking.}
\label{fig:main_ising_comparison}
\end{figure}

With $u=t/\tau$, the integrable scan uses
\begin{equation}
s(u)=\sin^2\!\left[\frac\pi2\sin^2\!\left(\frac{\pi u}{2}\right)\right],
\qquad H_{\rm drive}=H(s)+\dot s\widetilde A_s,
\end{equation}
at $\tau=48$, $[\Delta,\Omega]=[1.05,16.5]$, $\gamma=0$. The Supplemental Material specifies the separate integrable refinement protocols. The nonintegrable scan uses $s=u$, $[\Delta,\Omega]=[2.93624783,21.14624125]$, $\gamma=10^{-4}$, and $\tau=1,2,4,8,16$ at the measured orders $d=5,10,15,20,25,30$.

For normalized neural endpoint states $|\psi_{\theta,i}\rangle$, $|\psi_{\theta,f}\rangle$, propagation starts from $|\psi_{\theta,i}\rangle$. Define
\begin{equation}
\begin{split}
I_{\rm NN}&=\|(1-|\psi_{\theta,f}\rangle\langle\psi_{\theta,f}|)|\psi(\tau)\rangle\|^2,\\
I_{\rm GS}&=\|(1-|0(1)\rangle\langle0(1)|)|\psi(\tau)\rangle\|^2.
\end{split}
\label{eq:current-observables}
\end{equation}
Projection residuals avoid subtracting nearly equal floating-point numbers. The phase-insensitive distance reported in grid checks is $D_{\rm proj}(\psi,\phi)=\sqrt{1-|\langle\psi|\phi\rangle|^2}$ for normalized states. The phase-aligned vector distance used in the amplitude budget is instead $\delta(\psi,\phi)=\sqrt{2-2|\langle\psi|\phi\rangle|}$, with $D_{\rm proj}\le\delta\le\sqrt{2}D_{\rm proj}$. Agreement between adjacent grids does not by itself bound either distance to the continuous-time solution. Exact diagonalization supplies a reference distinct from the neural training target; it is a numerical diagnostic, rather than an independently certified exact eigenvector. In these production runs it does not replace the trained initial state.

The production scans in Table~\ref{tab:params} freeze $K=H+\dot s\widetilde A_s$ at each midpoint, apply the fourth-order Taylor action $\sum_{r=0}^4(-i\delta t K)^r/r!$, and normalize the state~\cite{Higham_2008}. Grid refinement probes the combined effects of midpoint freezing, Taylor truncation, and normalization.

For the integrable scan in Fig.~\ref{fig:main_ising_comparison}(a), $d=20$ and 9600 steps give $I_{\rm GS}\approx3.85\times10^{-10}$ and $I_{\rm NN}\approx4.12\times10^{-10}$. The matched bare run gives $I_{\rm GS}=5.47\times10^{-10}$. The initial error of $3.73\times10^{-10}$ limits attribution to the filter.

\begin{figure}[!b]
\centering
\includegraphics[width=0.375\textwidth]{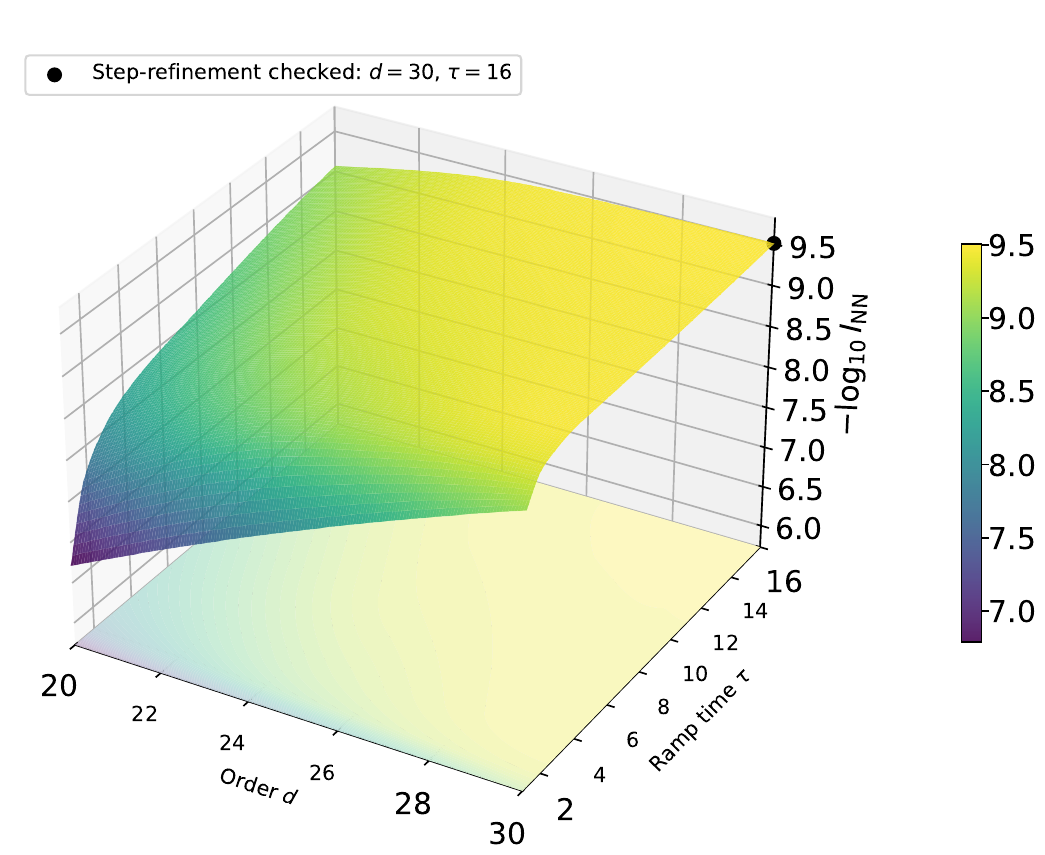}
\captionsetup{justification=paperjustified,singlelinecheck=false,format=plain}
\caption{Nonintegrable Ising time--order scan. The surface and pale base projection interpolate 15 computed combinations of $d=20,25,30$ and $\tau=1,2,4,8,16$ in $-\log_{10}I_{\rm NN}$ for display only. These points form the high-order subset of the 30-point scan in Fig.~\ref{fig:main_ising_comparison}(b), using $400\tau$ steps. The black marker highlights the refinement check at $d=30$, $\tau=16$; its last refinement changes $I_{\rm NN}$ by $1.52\times10^{-13}$. Interpolation establishes neither additional computed points nor an unsampled-order minimum. 15 computed points; same trained endpoints; finest grid: 400 steps per unit time. Non-integrable FFNN + CD; interpolation for display only.}
\label{fig:main_result}
\end{figure}

At $d=30$, $\tau=16$, and 6400 steps, Fig.~\ref{fig:main_ising_comparison}(b) gives $I_{\rm NN}=3.12\times10^{-10}$, with $I_{\rm GS}=3.07\times10^{-10}$ and initial error $3.05\times10^{-10}$. Figure~\ref{fig:main_result} interpolates the high-order subset. The Supplemental Material gives refinement data and separate continuous-time certificates for frozen protocols.

For the unregularized analytical Chebyshev truncation, the scalar uniform error is
\begin{equation}
\makebox[\linewidth]{$\displaystyle
\begin{gathered}
\left\|P_{2d-1}(\omega)-\frac1\omega\right\|_{\infty,[\Delta,\Omega]}
=\varepsilon_d,\\
\varepsilon_d=\left(\frac1\Delta+\frac1\Omega\right)q^d,\quad
q=\frac{\Omega-\Delta}{\Omega+\Delta}.
\end{gathered}$}
\label{eq:eps-d}
\end{equation}
For a smooth isolated ground state, an exact initial ground state, a monotone path from 0 to 1, and uniform coverage of every ground-state-coupled transition, continuous-time propagation with this truncated series satisfies
\begin{equation}
1-F\le\min\{1,Cq^{2d}\},\quad
C=\left(\frac1\Delta+\frac1\Omega\right)^2\int_0^1\mathcal V(s)\,ds,
\label{eq:eps-poly}
\end{equation}
Here $\mathcal V$ is the exact-ground-state variance of $\partial_sH$, and $F$ is the fidelity to the exact final ground state. Equation~\eqref{eq:eps-d} is the exact scalar error of the analytical truncation, and Eq.~\eqref{eq:eps-poly} bounds its continuous-time leakage under the conditions above. For production Remez filters, the budget requires the actual residual on covered transitions and a separate residual contribution from every uncovered nonzero coupling. Sampled windows and coupling thresholds alone cannot establish continuous-path coverage. Appendix~\ref{sec:app-errors} gives the general budget, and the Supplemental Material derives it and documents certificates for the specified sectors, frozen inputs and arithmetic models.

For a single-site seed and nearest-neighbor interactions, each highest-commutator Pauli term has weight at most $\min(L,2d)$. This termwise bound leaves the total operator size and propagation cost undetermined.

Consider the open ferromagnetic Ising chain with longitudinal field $h_z=1/2$, transverse field $g(s)=0.5+0.3s$, and nearest-neighbor coupling $J=1$. The Supplemental Material proves a ground-state gap of at least $2^{-12}$ uniformly in the chain length, $s$, and all bond strengths $J_e\in[0,1]$ used for cutting. Start from the exact initial ground state and fix the duration $T$ and a smooth monotone schedule. For every fixed central interval $R$, the analytic Chebyshev filter with window $[\Delta,\Omega_d]$, $\Delta=2^{-15}$ and $\Omega_d=Ad/\log(d+2)$, obeys, for sufficiently large $A$ and $d$,
\begin{equation}
\sup_{L\ge |R|}\tfrac12
\|\rho^{\rm CD}_{L,d,R}(T)-\rho^0_{L,R}(1)\|_1
\le C_{R,T}d^{-\Delta/A}.
\label{eq:local-growth-window}
\end{equation}
At fixed $d$, the evolved and target marginals have thermodynamic limits for compatible central embeddings. The uniform bound also gives convergence to the infinite-volume target for any $d(L)\to\infty$. In infinite volume and on $L(d)\asymp d^{2\eta}$ with $0<\eta<\Delta/A$, the terminal local error is $O(q_d^d)$, where $q_d=(\Omega_d-\Delta)/(\Omega_d+\Delta)$ and $q_d^d\sim d^{-2\Delta/A}$. Appendix~\ref{sec:app-local-limit} points to the proofs and the moving-MPS corollary with a fixed $(32,32)$ FFNN correction, growing bond dimension and potentially exponential certification cost.

\section{Bose-Hubbard model}\label{sec:numerical}
We consider $N=3$ bosons on an open $4\times2$ lattice with the complete 120-dimensional fixed-number basis. The linear path is $t(s)=1+0.2s$, $U(s)=3-0.5s$, with $\tau=2$. The Bose--Hubbard Hamiltonian is
\begin{equation}
H_{\rm BH}=-t\sum_{\langle i,j\rangle}(b_i^\dagger b_j+b_j^\dagger b_i)
+\frac U2\sum_i n_i(n_i-1)-\mu\sum_i n_i.
\end{equation}
The chemical-potential term is constant in this sector. The filling $3/8$ is noninteger; this finite cluster does not establish an integer-filling Mott transition.

FFNN/VMC supplies both endpoint states. The Remez--Chebyshev scan uses $[\Delta,\Omega]=[2.13,19.99]$, $\gamma=10^{-4}$ and $d=1,\ldots,40$, with spectral polynomial evaluation in the midpoint propagator. A 1001-point path scan with coupling threshold $10^{-10}$ gives retained extrema $2.1314$ and $19.9809$, but does not certify inter-sample coverage or discarded couplings. A separate 2048-segment audit supplies a conditional continuous-path certificate for the declared sector, distinct from the production scan.

\begin{figure}[t]
\centering
\includegraphics[width=0.375\textwidth]{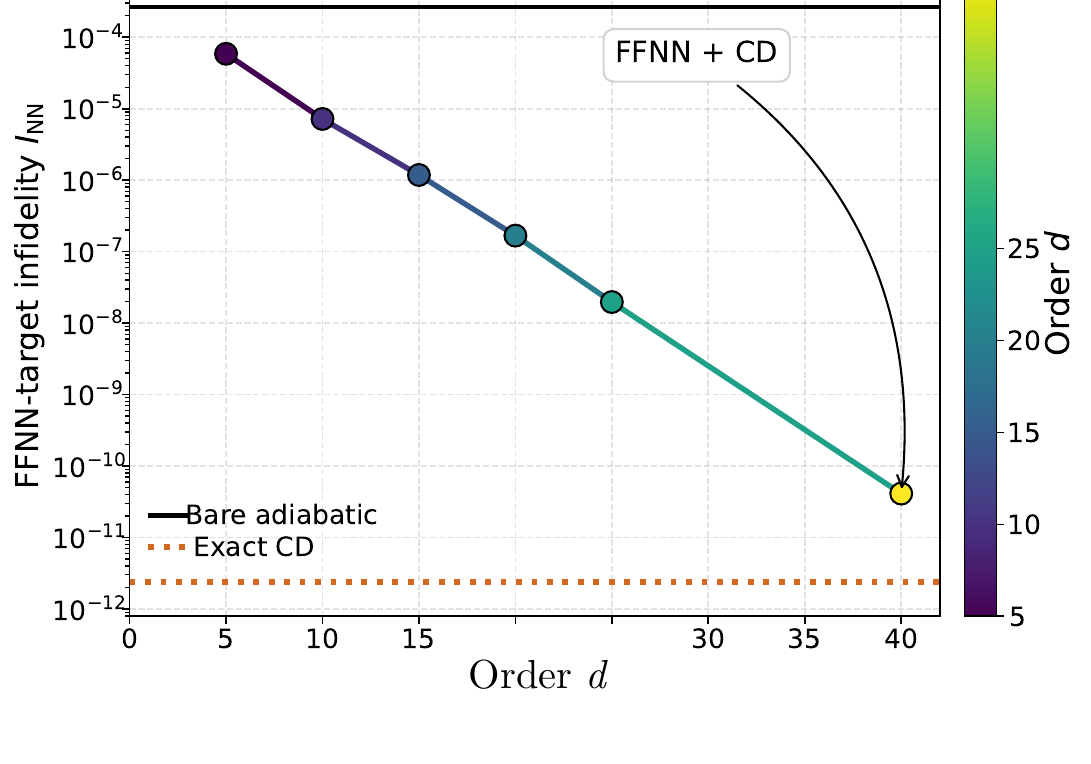}
\captionsetup{justification=paperjustified,singlelinecheck=false,format=plain}
\caption{Bose--Hubbard Remez--Chebyshev order scan for $d=5,10,15,20,25,40$ at $\tau=2$ and 4000 midpoint steps. Colors encode order and the ordinate is neural-target infidelity $I_{\rm NN}$. The bare and exact-CD reference lines use the same trained initial state, target checkpoint, duration and time grid as the polynomial-CD points. All plotted orders use the same spectral window. Same FFNN initial and target states; $\tau = 2$; 4000 midpoint steps for all methods.}
\label{fig:bose_vs_steps}
\vspace{-12pt}
\end{figure}

Figure~\ref{fig:bose_vs_steps} uses 4000 midpoint steps. In the matched 8000-step runs, bare, $d=40$ polynomial-CD, and finite-step exact-CD evolution give $I_{\rm GS}=2.65\times10^{-4}$, $4.43\times10^{-11}$, and $7.13\times10^{-12}$. Polynomial CD reduces the bare error by about $6.0\times10^6$, with $I_{\rm NN}=4.11\times10^{-11}$. The initial and target FFNN errors are $7.13\times10^{-12}$ and $5.13\times10^{-12}$. The exact-CD result is consistent with initialization-limited transport.

\section{Kitaev chain}\label{sec:kitaev}
We select the periodic Kitaev block at $k=8\pi/15$, with $t=1$, $\mu=0$, and the linear ramp $\Delta_p(s)=0.5(1+s)$ over $\tau=2$. The gap grows from about $2.03$ to $4$. The trained FFNN endpoints and both infidelities refer to this two-dimensional block. The Supplemental Material specifies the momentum grid.

The selected periodic Kitaev BdG block is
\begin{equation}
\begin{aligned}
H_k&=(-\mu-2t\cos k)\sigma_z+2\Delta_p\sin k\,\sigma_y,\\
\varepsilon_k^2&=(\mu+2t\cos k)^2+4\Delta_p^2\sin^2k.
\end{aligned}
\end{equation}
Its exact gauge potentials in this convention are
\begin{equation}
A_\mu=-\frac{\hbar\Delta_p\sin k}{\varepsilon_k^2}\sigma_x,
\quad A_{\Delta_p}=\frac{\hbar(2t\cos k+\mu)\sin k}{\varepsilon_k^2}\sigma_x.
\end{equation}

\begin{figure}[htbp]
\centering
\includegraphics[width=0.375\textwidth]{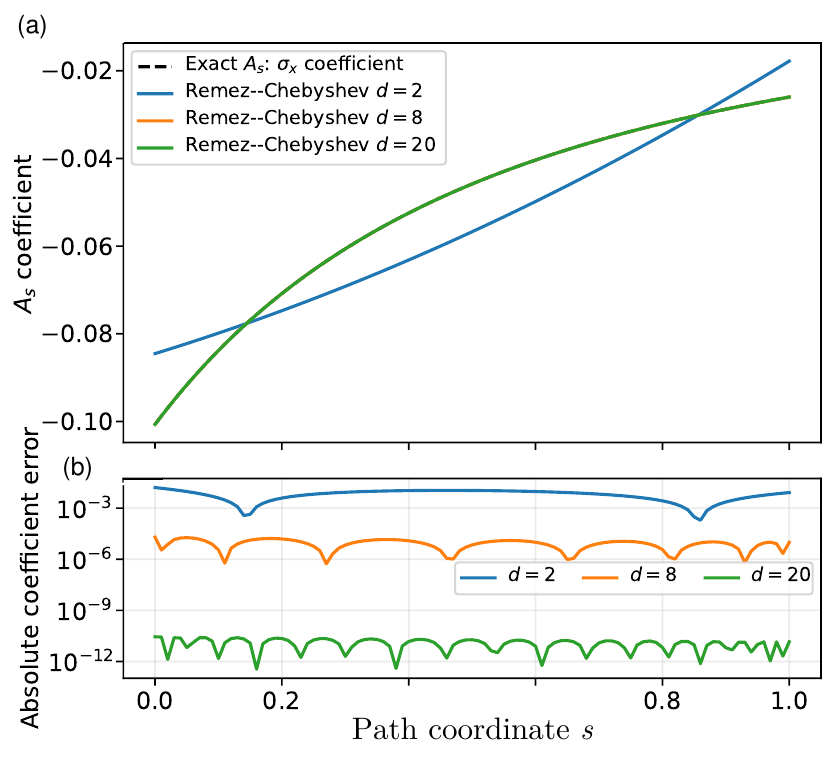}
\captionsetup{justification=paperjustified,singlelinecheck=false,format=plain}
\caption{Reconstruction accuracy of the adiabatic gauge potential for the selected Kitaev BdG block along the pairing path $\Delta_p(s)=0.5+0.5s$, with $k=8\pi/15$, $t=1$, and $\mu=0$. (a) Coefficient of $\sigma_x$ in the exact $A_s$ and its Remez--Chebyshev approximations at orders $d=2,8,20$. The $d=8$ and $d=20$ curves nearly overlap the exact result at this scale. (b) Absolute errors of the corresponding coefficients relative to the analytical result, shown on a logarithmic scale. Both panels use the spectral window approximately $[2.03,4]$ and $\gamma=0$. These are operator-reconstruction diagnostics, not state-infidelity curves.}
\label{fig:main_kitaev_original}
\end{figure}

The nonzero block transition is $2\varepsilon_k\le4$ for $\Delta_p\le1$, with equality at $\Delta_p=1$; thus the selected-block window is approximately $[2.03,4]$, with $\gamma=0$. The production coefficients use the same finite-grid weighted Remez exchange as above. Since $A_s=0.5A_{\Delta_p}$, the physical CD term is $A_s/\tau$. Figure~\ref{fig:main_kitaev_original} compares polynomial reconstruction with the analytical operator, and the Supplemental Material gives the exact momentum-space profiles.

At $d=20$, the 3200-step values of $I_{\rm NN}$ and $I_{\rm GS}$ both round to $2.26\times10^{-12}$; the initial FFNN ground-state error has the same scale, whereas the target-state error is $3.84\times10^{-19}$. Grid refinement slightly increases $I_{\rm NN}$, so its finite-step minimum is not an exact-CD accuracy limit. Selected endpoint and refinement results are reported in the Supplemental Material.

This periodic bulk-block benchmark excludes open-chain Majorana edge modes; other momentum sets require their own gap evaluation.

\subsection{Time-dependent FFNN--VMC dynamics}
We also evolved FFNN parameters by damped stochastic reconfiguration with Monte Carlo estimates and the Chebyshev CD term~\cite{Sorella_2005,Haegeman_2011}. The archived $L=8$, $d=10$ run gives $1.1\times10^{-5}$ infidelity against an independently integrated reference. Archived $L=20$ checks pass sampled refinement and variance tests at 4096 samples per step. The Supplemental Material reports a separate seed-resolved $L=20$ study at 8192--16384 samples per step. These diagnostics leave exact fidelity and asymptotic costs uncertified.

\begin{table}[h]
\centering
\caption{Selected finest-grid production observations. Every row in this table starts from a trained FFNN state. The first two rows are $L=8$ chains; BH has dimension 120 and Kitaev is a single two-dimensional block. $I_{\rm GS}$ is an independent diagnostic, not the training target.}
\label{tab:params}
\begin{ruledtabular}\begin{tabular}{lrrrr}
Case & $d$ & $\tau$/steps & $I_{\rm NN}$ & $I_{\rm GS}$\\
Ising, $h_z=0$ &20&48/9600&$4.12\!\times\!10^{-10}$&$3.85\!\times\!10^{-10}$\\
Ising, $h_z=0.5$ &30&16/6400&$3.12\!\times\!10^{-10}$&$3.07\!\times\!10^{-10}$\\
BH &40&2/8000&$4.11\!\times\!10^{-11}$&$4.43\!\times\!10^{-11}$\\
Kitaev block &20&2/3200&$2.26\!\times\!10^{-12}$&$2.26\!\times\!10^{-12}$\\
\end{tabular}\end{ruledtabular}
\end{table}
\section{Finite-size evidence and certified neural inputs}
\label{sec:new-certified}
The following experiments form a separate October 31 data series. The validated numerics employ ball arithmetic~\cite{Johansson_2017}. Throughout the manuscript and Supplementary Information, displayed decimal endpoints of certified intervals are rounded outward: lower endpoints downward and upper endpoints upward. Standalone certified lower and upper bounds use the same respective directions; ordinary numerical records and ratios use standard rounding. Exact certificate endpoints remain in the archived records. They use the open Ising path $J=1$, $h_z=1/2$, $\Gamma(s)=1/2+3s/10$, linear $s=t/\tau$, $\tau=1$, and the unregularized analytical truncated-series filter ($\gamma=0$). They are interpreted separately from the historical Remez scans above. Spin number is denoted by $L$, Hilbert-space dimension by $2^L$, and $d$ counts Chebyshev coefficients; the highest odd frequency power is $2d-1$.

The $L=4,6,8,10$ scans separate the first sampled order reaching a numerical target from a sufficient order obtained from an error bound. Additional training-budget and neural-input scans document fixed-budget accuracy and unresolved variance tolerances. The later interval and propagation certificates apply only to the declared saved inputs, coefficient definitions and schedules, rather than automatically certifying every earlier scan. Detailed protocol mappings and summarized certification outcomes are provided in the Supplemental Material; the complete failed-versus-passed records remain in the evidence repository.

For the new $L=10$ training comparison, the logarithmic neural amplitude is constrained by spatial reflection $R$ as
\begin{equation}
\log\psi_\theta(x)=\tfrac12\big[f_\theta(x)+f_\theta(Rx)\big].
\end{equation}
This constraint is used during training and evaluation, rather than imposed as a final state-vector projection. Three saved 800-step checkpoints initialize symmetric and unconstrained branches with the same parameter values, additional sampling budgets and optimizer settings. Each branch uses 600 further MC updates with 16384 retained samples per update and two hidden layers of width 32. The two ansatz choices need not produce the same starting wavefunction or subsequent sampling trace. Exact ground states are used only for post-update diagnostics; the updates use empirical MC weights. The common final checkpoint is used without selecting the lowest-error intermediate iterate.

The symmetric saved inputs have exactly zero odd-reflection probability. Their certified initial ground-state infidelity upper bounds range from $9.5055\times10^{-8}$ to $1.6032\times10^{-7}$. Relative to the matched additional-budget unconstrained branches, the total initial errors improve by approximately $2.97$--$5.73$ times, while conditional even-sector errors improve by approximately $1.79$--$3.61$ times. The final energy variances remain approximately $1.11\times10^{-5}$ to $1.87\times10^{-5}$, above the original $10^{-6}$ variance target. The observed state-accuracy improvement is therefore interpreted at the stated training budget; complete MC convergence and general training-success guarantees remain for further assessment.

For these new inputs, all three $d=25$ protocols remain above the $10^{-6}$ final-infidelity target. All three $d=32$ and all three $d=36$ protocols have validated continuous-time upper bounds below that target; the worst upper bounds are $8.9483\times10^{-7}$ and $3.7099\times10^{-7}$, respectively. Both input improvement and increased order contribute to this result. These certified successful orders are interpreted within the tested set; global minimality and optimality at equal control cost require further analysis. The three panels and complete certification settings are provided in the Supplemental Material.

For a normalized reference final state $v$ and exact continuous solution $\psi(T)$, let $q$ bound the norm of the target-orthogonal projection of $v$, and let $\eta$ bound $\|\psi(T)-v\|$. The posterior certificate is
\begin{equation}
I_{\rm GS}\le\min\{1,(q+\eta)^2\}
=\min\{1,q^2+2q\eta+\eta^2\}.
\label{eq:posterior-new}
\end{equation}
The initial-state and filter effects are already present in the propagated reference; adding their error bounds again would double count them. This posterior bound differs from the prior amplitude budget of Eq.~\eqref{eq:combined-budget}, in which separate filter and initialization bounds are combined before squaring.
The order dependence of this posterior enclosure need not follow the ratio $q_{\rm win}^{-8}$ between the prior envelopes at $d=32$ and $d=36$, where $q_{\rm win}=(b-a)/(b+a)$. Here $q$ denotes the propagated projection bound, not that spectral convergence factor; initialization, dynamical cancellation and the enclosure error also enter. The posterior error accounting for the selected protocol is retained with its archived certificate rather than inferred from the prior-envelope ratio.

A separate implementation rechecks the earlier $L=10,d=24$, seed-3101 protocol, using its earlier unconstrained saved input, by a full-1024-dimensional polynomial residual calculation. Its final infidelity lies in the outward-rounded interval $[9.788692066507,9.788692066601]\times10^{-6}$. This recheck reconstructs the physical model and does not use the earlier spectral-generator error bound, but shares the Arb arithmetic library and the untrusted trajectory witness. Its scope is a same-library implementation check of the earlier input; third-party validation and the new symmetric-input certificates are considered separately.

For the new $d=36$ inputs, a separate perturbation budget permits an additional initial-state distance of $10^{-5}$, a common reflection-preserving CD gain error of $10^{-6}$ and a relative duration error of $10^{-7}$, jointly. Duration changes use the explicitly specified $1/\tau$ CD-amplitude rescaling and keep the target Hamiltonian fixed. The worst final upper bound over the three declared input cases is $3.9357\times10^{-7}$. Arbitrary waveform errors, target changes, open-system noise and compiled hardware implementations would call for additional parameter-specific budgets.

For the selected Kitaev block, dephasing and depolarization simulations support the cumulative Pauli-jump extension in Appendix~\ref{sec:app-noise}.

For the specified exact-ground BH protocol, computer-assisted certificates bound continuous-time final infidelity away from zero over $\mathcal C_1(10)$, $\mathcal C_2(10)$ and $\mathcal C_3(10)$, the cap-defined coefficient classes in the Supplemental Material, without the short-phase assumptions of Appendix~\ref{sec:app-worstcase}. At production orders, optimized Ising and BH candidates have certified positive errors and local zero-free neighborhoods. Their exact-ground inputs and separately optimized coefficients differ from Table~\ref{tab:params}; the respective infidelities are of order $10^{-14}$--$10^{-13}$ and $10^{-13}$. These results establish neither global production-order optimality nor a uniform $cq^{2d}$ lower bound. The Supplemental Material, under Low-order class bounds and high-order local certificates, gives the coefficient domains, the exact Majorana representation, and the evidence records.

The resource estimates in Appendix~\ref{sec:app-scalability} are conditional. Existing representation results for gapped ground states, finite-time dynamics, and specific neural architectures do not establish fixed-accuracy scaling for our fixed-width tanh network~\cite{Hastings2007,Osborne2006,Sharir2022}. Some matched tests favor ground-weighted controls over the analytical polynomial. Assessing implementation costs also requires optimization, compilation, and control budgets. Digitized and digital--analog gains depend on the operator set, digitization order, and annealing schedule~\cite{GomezCadavid_Montalban_Dalal_Solano_Hegade_2024,Kumar_Hegade_Oliveira_Solano_GomezCadavid_AlbarranArriagada_2025,McKeever_Lubasch_2024}. Product-formula errors, noise, target uncertainty, and speed limits require separate budgets~\cite{Deffner_Campbell_2017}.

\vspace{-8pt}
\section{Conclusion}\label{sec:conclusion}
Our framework connects spectral-filter residuals, neural-input accuracy and propagation errors to sufficient-order criteria and continuous-time bounds for selected counterdiabatic protocols. Finite-size numerical tests complement these conditional guarantees. For a specified exact-ground Bose--Hubbard path, computer-assisted coefficient-domain coverage establishes positive final-infidelity lower bounds at orders $d=1,2,3$. Separately, the shared-filter two-level theorem establishes a matching worst-case exponential rate under its stated short-phase and control-cap assumptions. These results address different optimization problems.

For production-order Ising and Bose--Hubbard protocols, endpoint-sensitivity analysis and local optimization identify low-error candidates whose strictly positive infidelities and zero-free coefficient neighborhoods are certified in continuous time. Further investigation may address global optimality over all coefficients at production orders, order-uniform asymptotic lower bounds for these fixed production paths and fixed-accuracy computational scaling. Numerical studies of qutrit counterdiabatic optimization motivate extensions to higher-dimensional encodings~\cite{Tancara_Albarran_2025}. Extending the present framework to such encodings and hardware-specific protocols requires explicit control synthesis, compilation and noise budgets, including locality and amplitude constraints~\cite{McKeever_Lubasch_2024,Yin_Li_Allcock_2022,Ji_Koenig_Polian_2024}.

For the specified longitudinal Ising path, the terminal fixed-region error is $O(q_d^d)$ on the stated growing chains and in infinite volume. A matching terminal lower bound for every fixed schedule and all sufficiently large orders remains open.

\bigskip
{\itshape Acknowledgments---}This work was supported by the National Natural Science Foundation of China (Nos. 12574375 and 12004231), the Fundamental Research Program of Shanxi Province (Grant No. 202203021211301), and the Research Project Supported by Shanxi Scholarship Council of China (Nos. 2023-028 and 2022-014).

\bibliographystyle{apsrev4-2}
\renewcommand{\bibsection}{\section*{References}}
\bibliography{reference}

\clearpage
\appendix
\captionsetup{font=small,skip=2pt,labelsep=period}
\setlength{\parskip}{0pt}
\setlength{\floatsep}{4pt plus 1pt minus 1pt}
\setlength{\textfloatsep}{6pt plus 1pt minus 1pt}
\setlength{\intextsep}{4pt plus 1pt minus 1pt}
\setlength{\dblfloatsep}{4pt plus 1pt minus 1pt}
\setlength{\dbltextfloatsep}{6pt plus 1pt minus 1pt}
\setlength{\abovecaptionskip}{2pt}
\setlength{\belowcaptionskip}{0pt}
\renewcommand{\topfraction}{0.95}
\renewcommand{\bottomfraction}{0.85}
\renewcommand{\textfraction}{0.05}
\renewcommand{\floatpagefraction}{0.75}
\renewcommand{\dbltopfraction}{0.95}
\renewcommand{\dblfloatpagefraction}{0.75}
\makeatletter
\setlength{\@fptop}{0pt}
\setlength{\@fpsep}{6pt plus 1fil}
\setlength{\@fpbot}{0pt plus 1fil}
\makeatother
\section*{End matter}
\appsection{Polynomial filter and continuous-time error bounds}{sec:app-agp}

For a smooth Hamiltonian path with $O=\partial_\lambda H$ and $\omega_{mn}=E_m-E_n$, the zero-diagonal exact AGP and its odd-polynomial approximation satisfy
\begin{equation}
\begin{aligned}
(A_\lambda)_{mn}&=-i\hbar\frac{O_{mn}}{\omega_{mn}},\quad m\ne n,\\
(\widetilde A_\lambda)_{mn}&=-i\hbar p_\lambda(\omega_{mn})O_{mn},
\end{aligned}
\label{eq:exact-agp-elements}
\end{equation}
with $(A_\lambda)_{nn}=0$. Within a degenerate eigenspace one fixes a gauge without dividing by a vanishing gap. On $0<\Delta\le|\omega|\le\Omega$, the squared-variable map and analytical truncated series are
\begin{equation}
x(\omega^2)=\frac{2\omega^2-\Omega^2-\Delta^2}{\Omega^2-\Delta^2},
\qquad
P_{2d-1}(\omega)=\omega\sum_{j=0}^{d-1}\beta_jT_j(x),
\label{eq:cheb-coeff}
\end{equation}
where $\beta_0=(\Delta\Omega)^{-1}$, $\beta_j=2(-q)^j/(\Delta\Omega)$ for $j\ge1$, and $q=(\Omega-\Delta)/(\Omega+\Delta)$. Its uniform inverse-filter error is exactly $\varepsilon_d=(\Delta^{-1}+\Omega^{-1})q^d$ of Eq.~\eqref{eq:eps-d}. Production Remez coefficients and this analytical truncation are distinct constructions; the Supplemental Material gives the weighted minimax formulation, equioscillation proof and implementation details.

\subsection*{Leakage, regularization and sufficient order}
\label{sec:app-errors}
Let $H(\lambda)$ be a differentiable finite-dimensional Hermitian family with a smooth, normalized, nondegenerate ground state isolated from the rest of the spectrum, and let the schedule be monotone and differentiable. For exact ground-state initialization and a Hermitian transitionless reference with zero ground-state diagonal, Duhamel's identity gives the conditional continuous-time bound
\begin{equation}
\begin{aligned}
1-F&\le\min\!\left\{1,\left[\int_0^1r(\lambda)\sqrt{\mathcal V(\lambda)}\,d\lambda\right]^2\right\},\\
\mathcal V&=\sum_{m>0}|O_{m0}|^2,
\end{aligned}
\label{eq:general-leakage}
\end{equation}
where $|p_\lambda(\omega_{m0})-1/\omega_{m0}|\le r(\lambda)$ must hold on every ground-coupled transition. For a regularized filter on a covered interval,
$r\le\|p_\lambda-f_\gamma\|_\infty+\gamma^2/[\Delta(\Delta^2+\gamma^2)]$. Uncovered transitions require their residual-weighted sum to be bounded separately; a sampled maximum or a ground-state gap alone supplies neither certificate. With filter amplitude $a_{\rm filt}=\hbar^{-1}\int_0^1\|(A_p-A)|0\rangle\|d\lambda$, let $\delta_{\rm init}$ be the phase-aligned norm error of the normalized initial state and $\delta_{\rm num}$ bound the norm distance from the final normalized numerical state to its exact $H_p$ evolution. Then
\begin{equation}
1-F_{\rm num}\le\min\{1,(a_{\rm filt}+\delta_{\rm init}+\delta_{\rm num})^2\}.
\label{eq:combined-budget}
\end{equation}
A neural-target error adds the target-state amplitude distance inside the same sum. These are amplitude allowances, not independent infidelity probabilities. For the ideal analytical truncation, $C>0$ and $0<\epsilon<1$, solving $Cq^{2d}\le\epsilon$ yields
\begin{equation}
d_{\rm suff}=\max\!\left\{1,\left\lceil\frac{\ln(C/\epsilon)}{2\ln(1/q)}\right\rceil\right\}.
\label{eq:dmin}
\end{equation}
This is a sufficient design order, not a minimum inferred from a finite scan.

\appsection{Conditional resource and spectral bounds}{sec:app-scalability}

For the two-hidden-layer, width-$h$ FFNN, the real parameter count and single-configuration evaluation cost are
\begin{equation}
\begin{aligned}
P(L,h)&=Lh+h^2+4h+2,\\
\mathrm{cost}(M\ \text{configurations})&=O(MP).
\end{aligned}
\label{eq:app-params}
\end{equation}
For the lazy single-spin Metropolis chain with full support and log-amplitude range $R_\theta$, comparison with the uniform chain gives $\gamma_{\rm MC}\ge L^{-1}e^{-2R_\theta}$. Thus, if the width $h$, weight bound $B\ge1$ and drive norm $W_K$ grow at most polynomially, $R_\theta=O(\log L)$, polynomially many operator terms are accessible, and the inverse SR damping $\lambda_{\rm SR}^{-1}$ grows at most polynomially, then evaluation, warm-up, fixed-absolute-accuracy estimation and the damped variational solve have polynomial resource bounds. These conditions do not prove fixed-physical-accuracy scalability: representation, initialization, trajectory residual, spectral coverage and integration errors require separate budgets.

For a single-site seed and nearest-neighbor two-site interactions,
\begin{equation}
N_{\rm LR}(L,d)\le\sum_{s=1}^{\min(L,2d)}\binom{L}{s}3^s,
\label{eq:nlr}
\end{equation}
which is $O(L^{2d})$ at fixed $d$ but reaches $4^L-1$ when $2d\ge L$. This is a support/count bound, not a measured Pauli inventory or circuit depth. The full-operator Hilbert--Schmidt density weights every $O_{mn}$ by $|O_{mn}|^2$, whereas ground-state leakage uses only $|O_{m0}|^2$ and dynamical propagation. Consequently, low-frequency spectral concentration alone does not certify fidelity. \label{sec:em-krylov}

\appsection{Dynamical guarantees and numerical checks}{sec:app-worstcase}

\paragraph*{Shared-filter minimax rate.}
Fix $d\ge1$, $0<\Delta<\Omega$, $\tau>0$, $\Theta>0$ and a control cap $M$ independent of $d$, with $\hbar=1$. Define the real odd-polynomial class and its admissible subset by
\begin{equation}
\begin{aligned}
\mathcal P_d&=\{\omega Q(\omega^2):Q\in\mathbb R[z],\ \deg Q\le d-1\},\\
\mathcal A_d(M)&=\{p\in\mathcal P_d:\sup_{[\Delta,\Omega]}|\omega p(\omega)|\le M\}.
\end{aligned}
\label{eq:sm-filter-class-main}
\end{equation}
For $H_\omega(t)=(\omega/2)[\cos(\Theta t/\tau)\sigma_z+\sin(\Theta t/\tau)\sigma_x]$, let $\mathcal E_d=\inf_{p\in\mathcal A_d(M)}\sup_{\omega\in[\Delta,\Omega]}[1-F_\omega(p)]$, where one time-independent filter is chosen before the adversarial frequency. Assume exact ground initialization, continuous evolution, $\Omega\tau\le1$, $\Theta(1+M)\le1$, and $M\ge1+\Omega\varepsilon_1$. Then
\begin{equation}
\frac{\Theta^2}{\pi^2}\Bigl(1+\frac{\Delta}{\Omega}\Bigr)^2q^{2d}
\le\mathcal E_d\le
\frac{\Theta^2}{4}\Bigl(1+\frac{\Omega}{\Delta}\Bigr)^2q^{2d}.
\label{eq:worstcase-minimax}
\end{equation}
With $R(t)=e^{-i\Theta t\sigma_y/(2\tau)}$ and $r=1-\omega p$, the co-rotating Hamiltonian is $H_{\rm rot}=\omega\sigma_z/2-\Theta r\sigma_y/(2\tau)$; exact exponentiation and the scalar minimax identity give Eq.~\eqref{eq:worstcase-minimax}. When admissible, the relative-residual minimizer from the normalized Chebyshev extremal construction~\cite{Lin_Tong_2020_filtering} sharpens the same rate through $R_d=2q^d/(1+q^{2d})$. This fixed-path, shared-filter statement does not determine optimal frequency-dependent retuning or implementation cost.

\paragraph*{Local convergence and noise allowances.}
For the specified longitudinal Ising path, the Supplemental Material proves the growing-window local bound of Eq.~\eqref{eq:local-growth-window} from the uniform cut-path gap, per-site spectral residual and buffered propagation, and states the moving-MPS assumptions for convergence in probability. \label{sec:app-local-limit}
For Pauli-jump noise on an otherwise identical protocol with noiseless upper bound $B_0$, the no-jump branch gives
\begin{equation}
I_{\rm noisy}\le\min\{1,B_0+1-e^{-\Lambda}\},
\qquad \Lambda=\int_0^\tau\sum_jr_j(t)\,dt.
\label{eq:noise-budget}
\end{equation}
Here $\Lambda=\kappa\tau/2$ for the stated dephasing channel and $3\kappa\tau/4$ for isotropic depolarization. \label{sec:app-noise}

\paragraph*{Numerical verification.}
For the nonintegrable Ising production window, independently sampled residuals at $d=20,25,30$ are $1.45\times10^{-3}$, $3.58\times10^{-4}$ and $8.85\times10^{-5}$; they establish scalar-error scales, not comparative dynamical advantage. An adaptive DOP853 check of the selected Kitaev block gives $I_{\rm GS}\simeq2.26\times10^{-12}$ for exact CD and the $d=20$ Remez protocol, consistent with its initialization-limited scale. Neither residual sampling nor grid agreement certifies continuous-time accuracy by itself; protocol-specific interval and trajectory certificates are collected in the Supplemental Material.

\end{document}